\documentclass[aps,prl,reprint,superscriptaddress,amsmath,amssymb,nobibnotes]{revtex4-2}
\usepackage[T1]{fontenc}
\usepackage{graphicx}
\usepackage{microtype}
\usepackage[hidelinks]{hyperref}
\hypersetup{pdftitle={Quasi-Static Approach to Solid-Solid Nucleation},pdfauthor={Weijian Jiang, Hongyu Yu, Wan-Jian Yin}}

\begin{document}
\title{Quasi-Static Approach to Solid-Solid Nucleation}

\author{Weijian Jiang}
\affiliation{College of Energy, Soochow Institute for Energy and Materials InnovationS (SIEMIS), and
Jiangsu Provincial Key Laboratory for Advanced Carbon Materials and Wearable Energy Technologies,
Soochow University, Suzhou, 215006, China}
\affiliation{Hefei National Laboratory, Hefei 230088, China}
\author{Hongyu Yu}
\email{hongyuyu20@fudan.edu.cn}
\affiliation{Key Laboratory of Computational Physical Sciences (Ministry of Education), Institute of
Computational Physical Sciences, State Key Laboratory of Surface Physics, and Department of Physics,
Fudan University, Shanghai, 200433, China}
\author{Wan-Jian Yin}
\email{wjyin@suda.edu.cn}
\affiliation{College of Energy, Soochow Institute for Energy and Materials InnovationS (SIEMIS), and
Jiangsu Provincial Key Laboratory for Advanced Carbon Materials and Wearable Energy Technologies,
Soochow University, Suzhou, 215006, China}
\affiliation{Hefei National Laboratory, Hefei 230088, China}

\begin{abstract}
Resolving atomic-scale nucleation in solid-solid phase transitions is a formidable challenge that
typically relies on computationally expensive dynamical simulations. Here, we introduce an efficient
quasi-static approach that extends classical nucleation theory by explicitly incorporating both the
concerted energy barrier at the nucleus core and the interfacial strain energy. Our framework
accurately predicts critical sizes, nucleation barriers, and transition pathways for benchmark
systems like GaN and NaCl, achieving remarkable agreement with metadynamics while being three orders
of magnitude more computationally efficient. By applying an adiabatic spin-lattice method to the
martensitic transformation in iron, we discover new near-Kurdjumov-Sachs (K-S) mechanisms with lower
barriers that closely align with experimental orientation relationships. This work establishes an
efficient approach for resolving atomic-level mechanisms in solid-solid nucleation without relying
on enhanced-sampling dynamical simulations for mechanism identification.
\end{abstract}
\maketitle
\begin{figure}[tbp]
  \centering
  \includegraphics[width=\columnwidth]{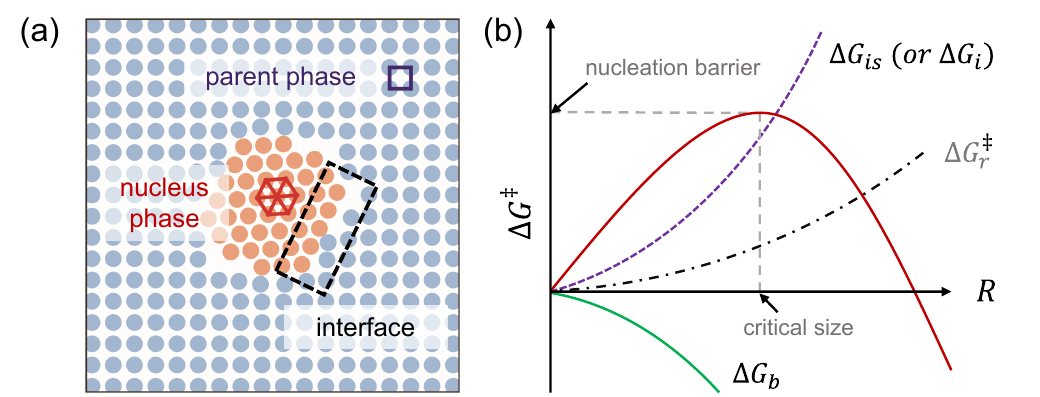}
  \caption{Schematic of solid-solid nucleation. (a) Illustration of a nucleus phase nucleating within a parent
phase, highlighting the interface structure. (b) Comparison of nucleation energy penalties: CNT
typically considers only interface energy (\(\Delta G_{i}\)) [Eq.~\eqref{eq:1}], revised
CNT~\cite{ref21} includes interface and strain energy (\(\Delta G_{is}\)) [Eq.~\eqref{eq:2}], while
our approach further incorporates the displacement energy (\(\Delta G_{r}^{\ddagger}\)) to account
for the concerted barrier at the nucleus core [Eq.~\eqref{eq:3}].}
  \label{fig:1}
\end{figure}

Solid-solid phase transitions (SSPTs) govern the behavior of a vast array of geological, mechanical,
and functional materials, often yielding phases with exceptional properties. Striking examples
include martensitic phase transition~\cite{ref1,ref2} and the graphite to cubic or hexagonal diamond
transition~\cite{ref3,ref4,ref5}. The majority of realistic SSPTs proceed via nucleation and growth,
where a nucleus of the stable phase forms within the host phase, driven by the competition between
bulk free-energy gain and the interfacial energy penalty [Fig.~\ref{fig:1}]. Despite their ubiquity
and importance, resolving nucleation in SSPTs at the atomic scale remains a formidable challenge.
Because these transitions are typically reconstructive and involve high free-energy barriers, they
manifest as rare events that are inaccessible to direct molecular dynamics (MD) simulations, which
require prohibitive system sizes (\(>10^{4}\) atoms) and timescales
(microsecond-scale)~\cite{ref6,ref7}.

An idealized approximation is to study the concerted phase transition, in which the atoms move
uniformly and cooperatively. This approach relies on the observation that while the macroscopic
transition is nucleative, the atomic rearrangement within the nucleus core often follows a specific
concerted pathway~\cite{ref6,ref7,ref8}. The nucleation pathway was then determined by the concerted
pathways with minimum energy barriers~\cite{ref9,ref10,ref11} or minimum geometrical
displacement~\cite{ref2,ref8,ref12,ref13}. However, this approach often leads to nonphysical results
owing to the neglect of the interface between parent and nucleus phases. Another approach utilizes
enhanced sampling techniques like metadynamics (MetaD), which can simulate the dynamic nucleation
process~\cite{ref6,ref7,ref14,ref15,ref16}. However, the reliability of MetaD hinges critically on
the identification of system-specific collective variables (CVs), a non-trivial task where, for
example, the optimal CVs for the B1\(\to\)B2 transition in NaCl differ qualitatively from that of
B4\(\to\)B1 in GaN, even though both involve pressure-driven coordination changes~\cite{ref6,ref7}.

In classical nucleation theory (CNT) that was originally developed for solid-liquid phase
transition~\cite{ref14,ref16,ref17,ref18,ref19,ref20}, the nucleus free energies are the sum of the
gain (bulk energy, \(\Delta G_{b}\)) and penalty (interface energy, \(\Delta G_{i}\)), respectively,
as illustrated by [Fig.~\ref{fig:1}(b)] and Eq.~\eqref{eq:1}.

\begin{equation}
  \Delta G(R) = \Delta G_{b}(R) + \Delta G_{i}(R).
  \label{eq:1}
\end{equation}

Therefore, a physically transparent route to determining the critical nucleus size and nucleation
barrier lies in the static evaluation of the free energy as a function of nucleus radius (\emph{R}).
However, generalizing this static approach faces two fundamental obstacles: (i) the specific
concerted mechanism operating at the core is generally unknown \emph{a priori}; and (ii)
constructing a physically realistic interface between the nucleus core and the parent host is
non-trivial due to lattice mismatch and strain.

In this Letter, we introduce a quasi-static approach that overcomes these limitations to rapidly
characterize solid-solid nucleation (SSN). We combine a geometric enumeration of all possible
concerted pathways with an energy-based displacement-field model and extend CNT to include the
concerted barrier at the core. This allows us to consider all the possible nucleation mechanisms,
construct the nucleus-host interface without \emph{ad hoc} assumptions and calculate both the
concerted barriers at the core and the strain energy at the interface. We demonstrate that this
method yields critical sizes, nucleation barriers, and transition pathways that agree remarkably
well with computationally expensive MetaD and experimental observations for benchmark systems such
as GaN and NaCl, providing a rigorous yet efficient alternative to dynamical simulations. As a
pivotal application, we employ this framework to investigate the martensitic phase transition in Fe,
via an adiabatic spin-lattice method and discover new mechanisms (M1) exhibiting lower barrier than
previously observed ones.

The static approach for nucleation phase transition was previously used to study graphite-to-diamond
transition by adding strain energy induced by solid-solid interface into penalty
energy~\cite{ref21},

\begin{equation}
  \Delta G(R) = \Delta G_{b}(R) + \Delta G_{is}(R).
  \label{eq:2}
\end{equation}

However, in this case, the concerted pathway during graphite-diamond nucleation was obtained from
experiments thus not able to extend to the general case. Meanwhile, it neglects the energetic
penalty associated with the concerted atomic displacements at core as in Fig.~\ref{fig:1}. In this
work, we extend the CNT by introducing a path-dependent core rearrangement barrier, \(\Delta
G_{r}^{\ddagger}\), to account for the concerted atomic rearrangements required for nucleus
formation. We define a path-dependent free energy,

\begin{equation}
  \Delta G^{\ddagger}(R,m) = \Delta G_{b}(R) + \Delta G_{is}(R,m) + \Delta G_{r}^{\ddagger}(R,m),
  \label{eq:3}
\end{equation}

where \(m\) labels a concerted mechanism or path. Here \(\Delta G_{r}^{\ddagger}\) is the excess
barrier associated with concerted atomic rearrangement at the nucleus core. At 0 K and fixed
pressure, the corresponding enthalpy form is used~\cite{ref22}. We will show that the addition of
\(\Delta G_{r}^{\ddagger}\) is crucial for obtaining correct nucleation mechanisms.

We take B4-B1 SSN on GaN to show how our approach works. The bulk term (\(\Delta G_{b}\)) can be
obtained by direct total energy calculations for B1 and B4 phases. The concerted barrier \(\Delta
G_{r}^{\ddagger}\) for B4-B1 phase transition at core is difficult to be determined since there are
numerous paths. Although those paths can be exhaustively enumerated by recently-developed crystal
structure match (CSM) approaches~\cite{ref8,ref12,ref23}, there is no available approach to identify
the optimal one with minimum \(\Delta G_{r}^{\ddagger}\) among them. Moreover, a pathway that
minimizes the \(\Delta G_{r}^{\ddagger}\) may not necessarily minimize the \(\Delta G_{is}\) and
thus \(\Delta G^{\ddagger}\). Namely, the best concerted path is not necessarily the operative
mechanism for nucleation.

\begin{figure*}[!t]
  \centering
  \includegraphics[width=\textwidth]{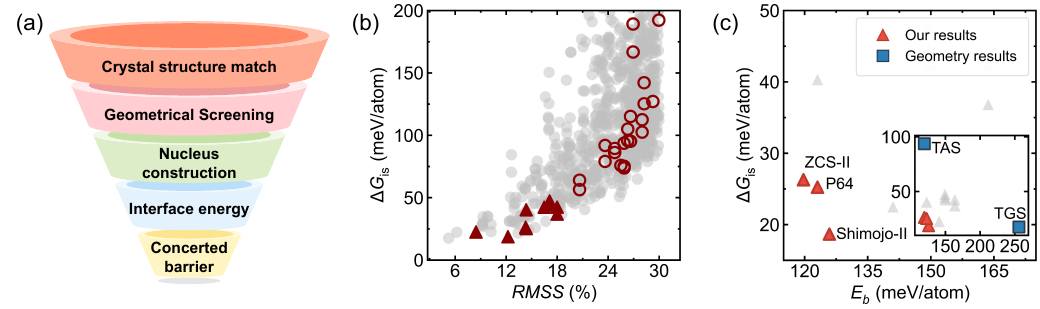}
  \caption{The screening workflow for SSN mechanisms and application on GaN B4-B1 phase transition. (a) The
screening workflow employs a hierarchical screening strategy, progressing from geometric criteria to
penalty energy and finally to concerted barriers. (b)~displays the correlation of \(\Delta G_{is}\)
and RMSS. After the screening of geometry (RMSD \(<\) 0.9 Å \& RMSS \(<\) 30\%) and penalty energy
(\(\Delta G_{is} < 50\,\text{meV/atom}\)), 10~mechanisms were subjected to
further~ssNEB~calculations with results presented in~(c). For comparison with previous studies, we
included the TGS and TAS mechanisms identified from previous geometry-based analyses in the~inset~of
(c).}
  \label{fig:2}
\end{figure*}

A nucleus-construction method based on displacement-field was used to rapidly construct a supercell
containing a B1 nucleus within a B4 host, with tunable shapes and sizes. It is able to generate a
smooth interface and ensures a sufficient simulation domain to accommodate strain relaxation,
enabling a quantitative assessment of the \(\Delta G_{is}\) (see Supplemental Material). All
possible concerted pathways (with supercell atoms \(N \le 16\)) between B1 and B4 phases have been
considered via CSM approach~\cite{ref8} and geometric criteria, root mean square strain (RMSS) and
root mean square displacement (RMSD), have been used for initial screening for low-barrier ones as
shown in Fig.~\ref{fig:2}(a). The quantitative correlations between RMSS/RMSD and the barriers have
been discussed in Supplemental Material and they exhibit a rough monotonic correlation, therefore,
geometric criteria can be used as an initial screening but not strict criterion to select the
optimal pathways. After geometrical screening, a total of 33 pathways were initially found. For each
concerted mechanism, we constructed the supercells with nucleus with different sizes and calculated
their \(\Delta G_{is}\). As the supercell usually contains tens of thousands atoms, the energy
calculations here rely on the well-trained machine learning potential (see Supplemental Material)
and then \(\Delta G_{is}\) can be obtained by \(\Delta G_{is} = E_{tot} - (N_{B1} \cdot E_{B1} +
N_{B4} \cdot E_{B4})\), where \(E_{B1}\), \(E_{B4}\), \(E_{tot}\) are the energies of nucleus B1,
host B4, and the supercell, and \(N_{B1}\) and \(N_{B4}\) are the number of atoms of nucleus B1 and
host B4. The whole screening process and results are shown in Fig.~\ref{fig:2}. After screening
criteria (\(\Delta G_{is} < 50\,\text{meV/atom}\)), 10 mechanisms were ultimately output and their
concerted barriers \(\Delta G_{r}^{\ddagger}\) were further calculated [Figs.~\ref{fig:2}(b) and
\ref{fig:2}(c)].

\begin{figure*}[!t]
  \centering
  \includegraphics[width=\textwidth]{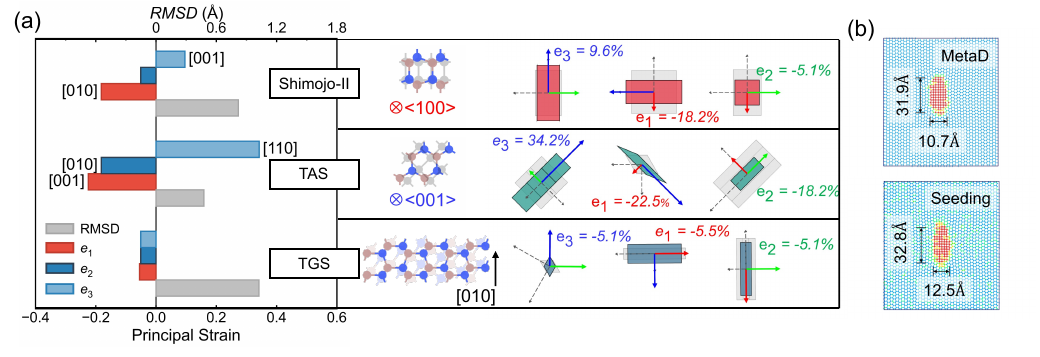}
  \caption{Theoretical Analysis of Different B4-B1 Phase Transition Mechanisms in GaN. (a) shows the RMSD and
principal strains for the B4 and B1 phases. We label the dominant strain orientations in the left
figure. Right figure depicts the atomic displacement modes and corresponding strain patterns along
the three principal axes for various mechanisms.~(b)~exhibits the nucleation structures formed under
identical conditions, based on the Metadynamics-derived mechanism and the optimal mechanism
identified through our quasi-static screening approach. Both methods identified the Shimojo-II
mechanism as the optimal one. The critical nucleus of the B1 phase is marked in red through the
structure matching algorithm.}
  \label{fig:3}
\end{figure*}

We note that the previously reported Tolbert-Alivisatos-Sowa (TAS)~\cite{ref24,ref25} and
Therrien-Graf-Stevanovic (TGS)~\cite{ref12} mechanisms are absent from our ten screened candidates.
TAS and TGS mechanisms have garnered attention due to their smaller RMSD (0.48 Å) and RMSS (5.2\%),
respectively. However, we find that TAS proceeds through a concerted process with a large amount of
shear in the~(001) plane (22.5\%), significant compression along the~[010] direction (34.2\%), and
expansion along the~[001] direction (18.2\%), see Fig.~\ref{fig:3}(a), while keeping the atomic
fractional coordinates almost unchanged. Therefore, TAS mechanism ranks among the lowest in terms of
concerted barriers but incurs very high \(\Delta G_{is}\) of \(\sim\!100\) meV/atom (\(\Delta
G^{\ddagger}= 213.4\,\text{meV/atom}\)) [Fig.~\ref{fig:2}(c)] and does not survive in our screening
process [Fig.~\ref{fig:2}(b)]. This serves as a prime example illustrating that the optimal
concerted transition does not necessarily correspond to the actual nucleation transition at the
core. In contrast, the TGS mechanism exhibits little lattice deformation but significant atomic
rearrangement, with Ga-N bonding along the~[100] and~\(\lbrack\overline{1}00\rbrack\) direction in
Fig.~\ref{fig:3}(a). This alternating zig-zag pattern, analogous to the Watanabe-Tokonami-Morimoto
(WTM) mechanism in the NaCl system~\cite{ref7}, significantly mitigates lattice distortion, thereby
reducing \(\Delta G_{is}\). However, it incurs an excessively high barrier for local atomic
rearrangement at core. This rationalizes why the TGS mechanism possesses the lowest strain energy
yet the highest concerted barrier [Fig.~\ref{fig:2}(c)]. The inapplicability of TAS and TGS
mechanisms illustrates that a mechanism derived via traditional lattice matching methods by
minimizing geometric metrics cannot simply be assumed to be the one most likely to occur under
nucleation phase transition.

Our ten screened mechanisms included previously reported Zhu-Cohen-Strobel-II (ZCS-II)~\cite{ref11}
and Shimojo-II mechanisms~\cite{ref26}. Striking a balance between the two extremes of TAS and TGS,
the Shimojo-II mechanism effectively compromises between lattice deformation and atomic
rearrangement. It involves compression along the~[010] and expansion along the~[001], where the
atomic rearrangement is coupled with this tensile and compressive deformation in a simple mode
[Fig.~\ref{fig:3}(a)]. According to the formula in Eq.~\eqref{eq:3}, the Shimojo-II mechanism has a
balanced concerted barrier and interface and strain energy, holds the lowest \(\Delta G^{\ddagger}\)
among twelve mechanisms and stands out as the optimal mechanism, which is consistent with
observations from both MetaD~\cite{ref6} and direct equilibrium MD simulations~\cite{ref26}. The
ZCS-II mechanism was previously discovered using the solid-dimer method and has a low energy barrier
for concerted transition~\cite{ref11}, in agreement with our results in Fig.~\ref{fig:2}(c).
However, it is not the optimal nucleation mechanism owing to its high \(\Delta G_{is}\). Notably,
according to the revised CNT for SSPTs (Eq.~\eqref{eq:2}) by Khaliullin \emph{et al.}~\cite{ref21},
the TGS mechanism exhibits the lowest \(\Delta G_{is}\) (17.5 meV/atom), inconsistent with the
dynamical simulation. These facts underline the crucial importance of incorporating both \(\Delta
G_{is}\) and \(\Delta G_{r}^{\ddagger}\) into \(\Delta G^{\ddagger}\).

Based on the established Shimojo-II mechanism, we can now determine the critical nucleus size and
nucleation barrier at specific temperatures and pressures through the seeding
technique~\cite{ref19}. A supercell containing 12,800 atoms with a B1 nucleus embedded within a host
B4 phase was constructed and served as the initial configuration for the subsequent MD simulations.
By monitoring the growth or shrinkage of nucleus with different sizes, the critical size can be
obtained as shown in Fig.~\ref{fig:3}(b). More details can be seen in Supplemental Material. For
comparison, we performed a MetaD simulation on the same system, a setup consistent with \emph{prior}
studies~\cite{ref6} (see Supplemental Material for more details). We extracted snapshots from the
nucleation phase, performed structural optimization at constant volume, and calculated their
enthalpies to pinpoint the critical nucleus configuration. Notably, this configuration is consistent
with the critical shape and size derived from our approach [Fig.~\ref{fig:3}(b)]. In contrast, the
computational efficiency of our static approach is three orders of magnitude higher than that of
MetaD simulations.

Similar to the above case of B4-B1 transition in GaN, our approach was also applied to the B1-B2
transition in NaCl~\cite{ref7} and it correctly identified the WTM mechanism consistent with
expensive MetaD simulations (see Supplemental Material), confirming that our quasi-static approach
can determine the nucleation mechanism with much higher efficiency than dynamic simulations.

Next, we will show our approach can be used in phase transition in magnetic systems. The martensitic
transition of iron (Fe) represents a cornerstone in SSPT. However, the transition mechanism is a
long-standing puzzle, due to the complex coupling between structural and magnetic transition.
Previously proposed mechanisms are based on minimizing crystallographic change such as the Bain
mechanism~\cite{ref1,ref27}, minimizing atomic displacements such as the Therrien-Stevanovic (TS)
mechanism~\cite{ref2}, or minimizing strain change such as J1 mechanism~\cite{ref8}. As shown above
in the cases of GaN and NaCl, those geometrical descriptors are not accurate for determining the
low-lying energy barriers of nucleation. The situation becomes more complicated in Fe martensitic
transition, which involves a transition from an FCC structure with antiferromagnetic (AFM) or
paramagnetic (PM) to a BCC structure with ferromagnetic (FM). Current research identifies the
pathways based on DFT calculations on fixed magnetic order, thereby neglecting magnetic degrees of
freedom along the path, often resulting in unreasonable results. For example, no barrier was found
in Bain path during ssNEB calculations for FCC (BCC) transition to BCC (FCC) with fixed FM (AFM)
order see Supplemental Material and Ref.~\cite{ref2,ref27}.

\begin{figure}[tbp]
  \centering
  \includegraphics[width=\columnwidth]{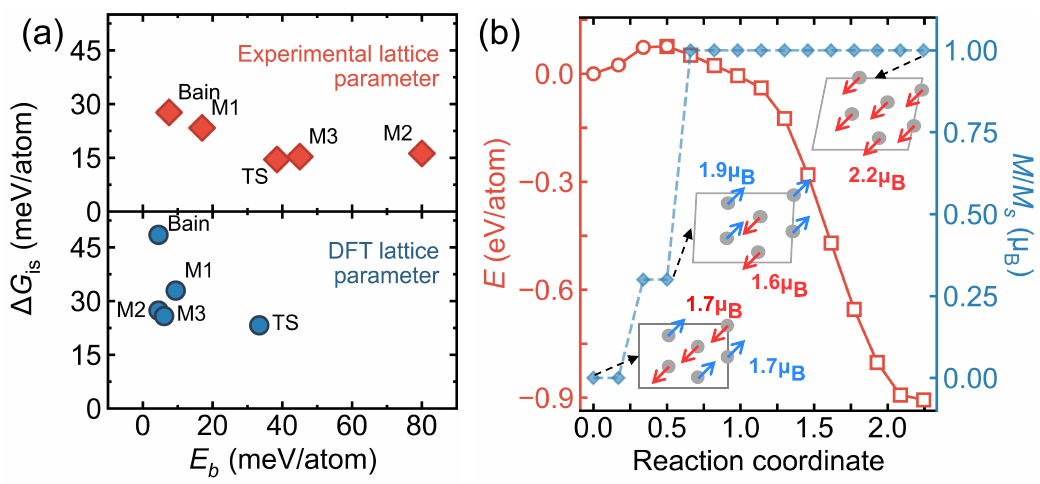}
  \caption{Martensitic Phase Transformation of Fe. (a) shows the screening results at experimental and DFT
lattice parameters. (b)~illustrates the atomic transformation pathway of the M1 mechanism and the
corresponding changes in magnetic ordering states, where the transition state (TS) is identified as
a~ferrimagnetic~state. The magnitude and direction of the magnetic moments are labeled for each
configuration. The magnetic order parameter (\(M/M_{s}\)), defined by the sum of unit spin vectors,
is used to quantify the AFM-to-FM transition.}
  \label{fig:4}
\end{figure}

Our quasi-static approach combined CSM and magnetic order match (MOM), realized an adiabatic
spin-lattice coupling based on a SpinGNN model~\cite{ref28,ref29,ref30}. It enables the global
search of magnetic order and moment simultaneously during structural transition and capture the
minimum energy path including magnetic orders (more details in Supplemental Material). The approach
was applied on the FCC-AFM to BCC-FM transition. Since the transition barrier and path are found to
be sensitive to the lattice parameters~\cite{ref31,ref32}, the calculations are performed on both
the experimental and calculated lattice parameters. The results reveal a finite barrier of 4.5 (7.5)
meV/atom for theoretical (experimental) parameters along bain path, as shown in Supplemental
Material. The screening process shows that although Bain has the lowest \(\Delta G_{r}^{\ddagger}\),
it has high \(\Delta G_{is}\) during nucleation as those mechanisms require large strains along
specific planes such as \{111\} and \{225\}~\cite{ref1,ref2,ref31,ref33}. TS mechanism, previously
found to have minimal strain, has low \(\Delta G_{is}\) but large \(\Delta G_{r}^{\ddagger}\) (56.6
meV/atom). In contrast to those conventional mechanisms, we discovered three new mechanisms, M1
(\(\Delta G^{\ddagger}=42.3\,\text{meV/atom}\)), M2 and M3, which have balanced lattice deformation
and concerted barriers. As shown in Fig.~\ref{fig:4}(a), the quantitative results depend on the
chosen lattice parameters, but in general, the new mechanisms particularly M1, are superior to Bain
and TS mechanisms, by considering the revised free energy formula [Eq.~\eqref{eq:3}].
Fig.~\ref{fig:4}(b) illustrates the atomic transition path and magnetic transition path of the M1
mechanism, in which the~concerted transition state~is a structure with a~ferrimagnetic state.
The~nucleus boundary~also exhibits a clear~magnetic demarcation (see Supplemental Material). Through
orientation analysis, we found that the M1 mechanism exhibits a near Kurdjumov-Sachs (K-S)
orientation relationship, which is consistent with experimental observations of the martensitic
transformation in pure iron and low-carbon steels~\cite{ref32}.

In conclusion, we have advanced the classical nucleation theory of SSN by explicitly incorporating
the previously overlooked barriers of atomic rearrangement at the nucleus. By integrating geometric
screening with thermodynamic and kinetic analysis, our hierarchical framework overcomes the
limitations of traditional models that rely on purely geometric criteria or oversimplified concerted
transition assumptions, while demonstrating three orders of magnitude greater efficiency than
metadynamics simulations, as evidenced by our benchmarks on GaN and NaCl. The application to the
martensitic transformation in iron resolves long-standing discrepancies regarding optimal
mechanisms. By accounting for spin-lattice coupling, we identify a~near-Kurdjumov-Sachs relationship
mechanism~that aligns closely with the experimental orientation relationships observed in pure iron
and low-carbon steels. The generality and computational efficiency of our approach demonstrate its
applicability to SSN in diverse systems, offering a robust and practical solution for resolving
atomic-level transformation mechanisms.

\begin{acknowledgments}

We acknowledge helpful discussions with Fangcheng Wang, Qiushi Huang and Muting Xie. We acknowledge
funding support from the Innovation Program for Quantum Science and Technology (Grant No.
2024ZD0300102).

\end{acknowledgments}

\makeatletter
\let\auto@bib@innerbib\@empty
\makeatother

\end{document}